\pdfoutput=1
\documentclass[11pt]{article}

\usepackage[a4paper,margin=2.5cm]{geometry}
\usepackage[T1]{fontenc}
\usepackage{lmodern}
\usepackage{cite}
\usepackage{amsmath,amssymb,amsfonts}
\usepackage{algorithmic}
\usepackage{graphicx}
\usepackage{textcomp}
\usepackage{xcolor}
\usepackage{listings}
\usepackage{minted}
\usepackage{url}
\usepackage{subcaption}
\usepackage{pifont}
\usepackage{booktabs}
\usepackage{array}
\usepackage[acronym]{glossaries}

\usepackage{tikz}
\usetikzlibrary{arrows.meta, positioning, shapes.geometric, fit, calc}

\usepackage[colorlinks=false,pdfborder={0 0 0}]{hyperref}

\def\BibTeX{{\rm B\kern-.05em{\sc i\kern-.025em b}\kern-.08em
    T\kern-.1667em\lower.7ex\hbox{E}\kern-.125emX}}

\newenvironment{keywords}{\par\medskip\noindent\textbf{Keywords:}~}{\par}

\newacronym{AML}{AML}{AutomationML}
\newacronym{AR}{AR}{Application Recommendation}
\newacronym{LLM}{LLM}{Large Language Model}
\newacronym{OWL}{OWL}{Web Ontology Language}
\newacronym{RDF}{RDF}{Resource Description Framework}
\newacronym{RML}{RML}{RDF Mapping Language}
\newacronym{SHACL}{SHACL}{Shapes Constraint Language}

\title{Zero-Shot Fault Diagnosis of an Aircraft Fuel System via Model Context Protocol-Based Knowledge Graph Querying and LLMs}

\author{Franz C. Kunze\textsuperscript{1}, Felix L. Janzen\textsuperscript{2}, Manjinder Singh\textsuperscript{2},\\
Tom Westermann\textsuperscript{2}, Alexander Diedrich\textsuperscript{2}, Gianluca Manca\textsuperscript{1},\\
Felix Gehlhoff\textsuperscript{2}, Oliver Niggemann\textsuperscript{2}, Alexander Fay\textsuperscript{1}\\[1.5ex]
{\small\textsuperscript{1}Chair of Automation Technology, Ruhr University Bochum, Germany}\\
{\small\textsuperscript{2}Institute of Automation Technology, Helmut Schmidt University, Hamburg, Germany}\\[1ex]
{\small\texttt{franz.kunze@rub.de, felix.janzen@hsu.hamburg, singhma@hsu.hamburg,}}\\
{\small\texttt{westermt@hsu.hamburg, diedrica@hsu.hamburg, gianluca.manca@rub.de,}}\\
{\small\texttt{felix.gehlhoff@hsu.hamburg, niggemao@hsu.hamburg, alexander.fay@rub.de}}}

\date{}

\begin{document}

\maketitle

\begin{abstract}
This paper proposes a hybrid architecture for diagnosing cyber-physical systems that decouples structured symptom extraction from large language model (LLM) based reasoning. A timed automaton and deviation analysis produce severity-scored findings anchored in a knowledge graph combining AutomationML plant topology, Sensor, Observation, Sample, and Actuator/Semantic Sensor Network (SOSA/SSN) observation semantics, and behavioral state descriptions expressed via OpenMath. The LLM accesses this graph exclusively through a Model Context Protocol (MCP) server, issuing SPARQL queries on demand rather than receiving the graph as prompt context. Since the model operates solely on the plant model and a single run without prior fault examples, the approach constitutes a zero-shot diagnostic method. Evaluation on a simulated aircraft engine fuel system with nine fault scenarios yields a top-5 root cause accuracy of $76\%$, against a chance level of $23.8\%$ over a hypothesis space of 21 candidates, with the exact failure mechanism identified in $32\%$ of successful diagnoses, almost exclusively for the two sensor dropout faults. The results indicate that diagnostic performance is primarily driven by the expressiveness of the knowledge graph and the quality of the deviation annotations.

\end{abstract}

\par\medskip
\noindent{\small \copyright~2026 IEEE. Personal use of this material is permitted. Permission from IEEE must be obtained for all other uses, in any current or future media, including reprinting/republishing this material for advertising or promotional purposes, creating new collective works, for resale or redistribution to servers or lists, or reuse of any copyrighted component of this work in other works. Accepted for publication in the Proceedings of IEEE IECON 2026.\par}

\section{Introduction}\label{sec:introduction}
Cyber-physical systems (CPS) in industrial environments are typically instrumented with sensors that produce time-series data reflecting the dynamic behavior of individual components. Detecting and diagnosing faults in these systems is essential for informed maintenance decisions, yet it remains challenging \cite{diedrich2025modeling}. Data-driven approaches based on machine learning have shown the ability to identify faulty behavior earlier than manual inspection \cite{diedrich2024learningSD, Vranje2025}. Still, they require substantial amounts of labeled fault data from the target plant for training, data that is scarce or unavailable for rare failure modes and newly commissioned systems.

A further challenge lies in the interpretability of diagnostic outputs. Conventional human-machine interfaces present operators with raw signals or abstract indicators that flag an anomaly without explaining its location or root cause. This lack of contextual information limits the practical benefits of predictive maintenance: if operators cannot understand the reasoning behind a diagnosis, they may distrust the system \cite{Jang2025, Herwig2025}. Since not every operator has the domain expertise to interpret complex dynamic signal behavior, intelligent assistance systems are needed that translate diagnostic results into human-readable explanations, whose quality directly affects maintenance response times and decision quality \cite{Rajaoarisoa2025}.

Recent progress in large language models (LLMs) offers a promising path toward such systems. Their ability to generate natural-language explanations, reason across heterogeneous context, and interact conversationally with operators makes them candidates for diagnostic support \cite{Merkelbach2024u, Liu2024}. 
However, applying LLMs to CPS diagnosis introduces fundamental challenges. LLM outputs are generated probabilistically and are not deterministically grounded in domain-specific knowledge \cite{Ji2023, Huang2025}.  
Multimodal LLMs still lack the modal alignment required for engineering time-series data \cite{Jin2024, Zhang2024}. Furthermore, existing approaches rely on vector-based retrieval-augmented generation (RAG), which captures semantic similarity but does not preserve the causal and topological relationships essential for fault propagation analysis \cite{He2024, Luo2024}. These limitations motivate a hybrid architecture in which structured, formally grounded diagnostic reasoning is separated from language-based explanation.

This paper presents a zero-shot diagnostic architecture that decouples structured symptom extraction from LLM-based reasoning. A timed automaton and rule-based deviation analysis produce severity-scored findings anchored in a knowledge graph combining AutomationML plant topology, Sensor, Observation, Sample, and Actuator/Semantic Sensor Network (SOSA/SSN) observation semantics, and behavioral state descriptions. The LLM accesses this graph exclusively through a Model Context Protocol (MCP) server, issuing queries using the RDF query language SPARQL on demand rather than receiving the graph as prompt context. 

The term \emph{zero-shot} is used here in a precise sense: the method uses no labeled fault data, no examples of prior diagnoses, and no predefined fault catalogue, and the language model is neither fine-tuned nor supplied with in-context fault examples; it reasons solely from the plant model and the deviation data of a single run. The approach is therefore model-based with respect to the plant \emph{structure}, as any model-based method is. Yet zero-shot with respect to the \emph{faults}, which are never enumerated or characterized in advance. This distinguishes it from classical model-based diagnosis, which presupposes complete behavioral models of all anticipated fault modes, and from supervised data-driven diagnosis, which presupposes labeled fault data. Within this setting, the language model contributes two capabilities that purely \mbox{graph-,} rule-, or model-based inference does not provide without per-fault engineering: it assesses whether observed deviations are consistent with physically plausible propagation paths in the plant topology, and it expresses the resulting root-cause hypotheses as operator-readable explanations, both without a manually created discrimination rule for each fault mode and without embedding the graph into the prompt, where vector-based retrieval would discard the causal and topological relations essential to fault propagation.

\section{Related Work}\label{sec:relatedwork}
LLMs are increasingly being applied to fault diagnosis across a range of complex systems. These models are explored not only for their fault-detection capabilities but also for their ability to provide interpretability, adaptability, and generalization in data-driven diagnostics. The state of the art is clustered into four areas: (A) diagnosis of discrete-event systems, (B) semantic plant models, (C) LLM-based fault diagnosis, and (D) hybrid and neuro-symbolic architectures.

\subsection{Diagnosis of Discrete Event Systems}
Timed automata and discrete-event formalisms have a long tradition in CPS diagnosis. Maier~\cite{maier2014online} developed the BUTLA and OTALA algorithms, the first online passive identification methods for timed automata, as well as the ANODA anomaly detector for cyber-physical production systems (CPPS).  
Leite et al.~\cite{leite2022automated} have presented an AutoML approach to discrete and hybrid fault diagnosis. Bozzano et al.~\cite{bozzano2025towards} have formulated time fault propagation graphs to analyze discrete event systems. Kunze and Fay~\cite{Kunze2024ACDG} introduce an Adaptive Causal Directed Graph that incorporates real-time actuator states to track evolving causal relationships during alarm floods in process plants. Christopher and Grastien~\cite{christopher2024critical} analyze the minimal number of observations required within a system to perform fault diagnosis.
Gao et al.~\cite{Gao2023} formulate diagnosis of timed DES as a reachability problem on zone automata, while El Bouzaidi Tiali and Amari~\cite{ElBouzaidiTiali2025} extend these methods to cyber-attack detection using timed automata and dioid algebra. Another approach applies Petri-net residuals to CPS diagnosis \cite{Basile2022} and, most recently, process mining with stochastic Petri nets as an interpretable diagnostic benchmark~\cite{Vitale2026}.

While these methods provide formally grounded diagnostic reasoning, they require complete behavioral models of all anticipated fault modes and do not address how to translate their outputs into human-readable explanations accessible to operators without domain expertise.

\subsection{Semantic Plant Models}
Formal information models provide the structural backbone for diagnosis. AutomationML represents physical components and connections as InternalElements and InternalLinks, but as an XML format, it does not natively support graph queries or ontological reasoning. \cite{Goncalves.2019} demonstrated an AutomationML-based ontology for sensor fusion, noting that AutomationML alone lacks mechanisms for querying and inference.
Westermann et al.~\cite{Westermann2025} address this gap with a declarative RML mapping that converts any AutomationML file to Resource Description Framework (RDF)/Web Ontology Language (OWL), allowing SPARQL queries and Shapes Constraint Language (SHACL) validation. On the observation side, SOSA/SSN provides a modular ontology for the needed components \cite{Janowicz2019}. 
Ramonat et al.~\cite{Ramonat2024ACDG} combine an AutomationML-derived plant model with an Adaptive Causal Directed Graph to identify root causes of deviations between simulation output and real plant data, demonstrating that structured plant models can support automated deviation analysis. However, existing work does not combine AutomationML plant topology, SOSA/SSN observation semantics, and behavioral state descriptions in a single queryable knowledge graph for LLM-based diagnosis.

\subsection{LLM-Based Fault Diagnosis}
Several works integrate LLMs with traditional diagnosis tools to improve explainability and operator support. Dave et al.~\cite{dave2024integrating} combine a physics-based diagnostic tool with an LLM to improve fault interpretability in nuclear power plants. Their PRO-AID architecture uses a symbolic engine as an intermediary that constrains the LLM output space, which demonstrably reduces hallucinations. In software engineering, LLMs have been applied to fault localization through prompt engineering and fine-tuning: AutoFL~\cite{kang2024quantitative} provides rationales for fault hypotheses while navigating large code bases, and LLMAO~\cite{yang2024large} localizes faults at the line level without relying on test-coverage data, surpassing traditional ML-based methods. Further studies use LLMs to construct diagnostic models or to benchmark LLM capabilities on engineering tasks~\cite{merkelbach2024vqa, heesch2025evaluating}. 

From an industrial perspective, methods that adapt LLMs to multi-modal and time-series data report that performance is closely tied to prompt design and textual encoding, and that existing multimodal LLMs lack the domain-specific knowledge and modal alignment required for engineering tasks~\cite{lin2025fd,  muhlburger2024faultlines}. 
To address cross-domain generalization and data scarcity, textual representations of sensor data combined with fine-tuning achieve strong cross-dataset bearing-fault performance~\cite{tao2025llm}, while AAD-LLM~\cite{russell2024aad} enables multi-modal, zero-shot anomaly detection using pre-trained LLMs without retraining or finetuning.

A further line of work grounds LLM diagnosis in domain-specific knowledge graphs, motivated by the observation that ungrounded LLMs incorporate new knowledge poorly and hallucinate, rendering them unreliable without external grounding~\cite{Ma2025, Wang2025}. FDRKG-LLM couples an LLM with a domain knowledge graph~\cite{Ma2025} 

and WT-Fault-LLM combines graph reasoning with semantic vector retrieval on a wind-turbine fault knowledge graph~\cite{Wang2025}.

Despite this progress, existing LLM-based diagnostic approaches either require plant-specific fine-tuning or labeled fault data, rely on vector-based retrieval that discards topological and causal relationships, or embed domain knowledge directly into the prompt context rather than exposing it through a structured, queryable interface.

\subsection{Hybrid and Neuro-Symbolic Approaches}
Recent studies have highlighted the limitations of relying on purely retrieval-based LLM pipelines for industrial diagnosis. Chen et al.~\cite{Chen2025} survey large-model-based approaches for machine monitoring and fault diagnostics, identifying five main paradigms, more particular in-context learning, fine-tuning, retrieval-augmented generation, multimodal learning, and time-series approaches. 
The label-free TG-RL-RAG framework addresses the instability of RAG-based diagnosis under low fault frequency by replacing multiple expensive LLM calls with reinforcement-learning-guided retrieval \cite{Xu2026}. Causal-graph-augmented RAG shows that traditional Graph-RAG methods relying on simple graph traversal or semantic similarity fail to capture causal relationships aligned with the model's internal reasoning \cite{Wang2025CausalRAG}. Lukens et al.~\cite{Lukens2025EvaluationFramework} further reveal that retrieval-based methods outperform pure LLMs for label-matching tasks, but that linking observations to fault codes from technical manuals remains challenging without structured knowledge.

On the integration side, the Model Context Protocol (MCP) enables seamless integration between LLM applications and external data sources. Knowledge graphs exposed via MCP become grounded reasoning engines that the LLM can call into deterministically. SparqLLM introduces template-based SPARQL generation for stable queries in industrial settings \cite{Arazzi2025}. Beyond the protocol itself, the retrieval loop realized here follows the established pattern of interleaving reasoning steps with tool invocations \cite{yao2023react}, which a recent survey identifies as one of the dominant capability profiles of foundation-model-based agents in industrial settings \cite{henkel2026fmagents}. First applications of MCP in automation expose resource functions of a production system to an LLM agent \cite{vieiradasilva2025mcp}. The reliability of this access path depends on the quality of the generated queries: benchmark tests report that semantically correct SELECT queries remain difficult for current models and depend strongly on how the graph is presented \cite{meyer2024sparql}. De Boer et al.~\cite{deBoer2025} consolidate design patterns for LLM-neuro-symbolic systems, providing an architectural taxonomy that the present work instantiates.
\section{Approach}\label{sec:approach}
This paper proposes a novel approach for diagnosing CPS using LLMs. The approach proceeds in four stages. First, the components of the system and their interactions are represented in a structured engineering data exchange format, AutomationML. Second, the expected behavior of the system is described as a state machine. Third, a deviation analysis semantically characterizes the discrepancy between expected and observed behavior for the current operating state. Fourth, an LLM analyzes the resulting deviation descriptions together with the available system information to identify potential root causes and suggest corrective actions.

\begin{figure}[tb]
\centering
\begin{tikzpicture}[
    stage/.style={
        rectangle, draw=black, thick, rounded corners=2pt,
        minimum width=4.6cm, minimum height=0.8cm,
        align=center, font=\footnotesize\bfseries,
        fill=black!8, inner sep=3pt
    },
    io/.style={
        rectangle, draw=black!60, thin, rounded corners=1pt,
        align=center, font=\scriptsize,
        fill=white, inner sep=2pt
    },
    kgbox/.style={
        rectangle, draw=black, thick, rounded corners=3pt,
        minimum width=1.6cm,
        align=center, font=\footnotesize\bfseries,
        fill=black!5, inner sep=4pt
    },
    midlabel/.style={
        font=\scriptsize, align=center, fill=white, inner sep=1.5pt
    },
    stage arrow/.style={
        -{Stealth[length=4pt]}, thick, black!70
    },
    bi arrow/.style={
        {Stealth[length=4pt]}-{Stealth[length=4pt]}, thick, black!70
    },
    io arrow/.style={
        -{Stealth[length=3pt]}, thin, black!50
    },
]

\node[stage] (s1) {Stage~1\\Structural Representation};
\node[stage, below=0.7cm of s1] (s2) {Stage~2\\Behavior Description};
\node[stage, below=1.2cm of s2] (s3) {Stage~3\\Deviation Analysis};
\node[stage, below=0.7cm of s3] (s4) {Stage~4\\LLM-Based Reasoning};

\node[kgbox,
      right=2.3cm of s2,
      minimum height=4.3cm]
    (kg) {Knowledge\\Graph};

\node[io, below=0.4cm of s4] (out)
    {Ranked root-cause\\hypotheses (top-5)};
\draw[stage arrow] (s4) -- (out);

\draw[stage arrow] (s1.east) -- node[midlabel, above] {AML plant\\topology} (s1.east -| kg.west);
\draw[stage arrow] (s2.east) -- node[midlabel, above] {State-machine\\model} (s2.east -| kg.west);
\draw[stage arrow] (s3.east) -- node[midlabel, above] {Deviation\\annotations} (s3.east -| kg.west);

\draw[stage arrow] (s2) -- node[midlabel, right=1pt] {Time windows\\(automaton states)} (s3);

\draw[bi arrow] (kg.south) |- node[midlabel, above, pos=0.75] {MCP\,/\,SPARQL} (s4.east);

\node[io, left=0.3cm of s1] (i1) {P\&IDs, component\\specifications};
\node[io, left=0.3cm of s2] (i2) {Operating modes,\\transition conditions};
\node[io, left=0.3cm of s3] (i3) {Sensor observations\\(faulty run)};
\node[io, left=0.3cm of s4] (i4) {Diagnostic instructions,\\anonymized run IRI};

\draw[io arrow] (i1) -- (s1);
\draw[io arrow] (i2) -- (s2);
\draw[io arrow] (i3) -- (s3);
\draw[io arrow] (i4) -- (s4);

\coordinate (mid23) at ($(s2.south west)!0.5!(s3.north west)$);
\node[io, anchor=east] (ih) at ([xshift=-0.3cm]mid23) {Healthy\\reference runs};
\draw[io arrow] (ih.north east) -- ([xshift=2pt]s2.south west);
\draw[io arrow] (ih.south east) -- ([xshift=2pt]s3.north west);

\end{tikzpicture}
\caption{Overview of the four-stage diagnostic approach. Stages~1--3 each contribute to the knowledge graph (right). Stage~4 is triggered by the diagnostic instructions and the IRI of the anonymized run, and acts as the MCP client that queries the graph on demand. The state-machine model additionally provides the time windows used by the deviation analysis, and healthy reference runs serve both automaton learning (Stage~2) and residual computation (Stage~3).}
\label{fig:approach-overview}
\end{figure}
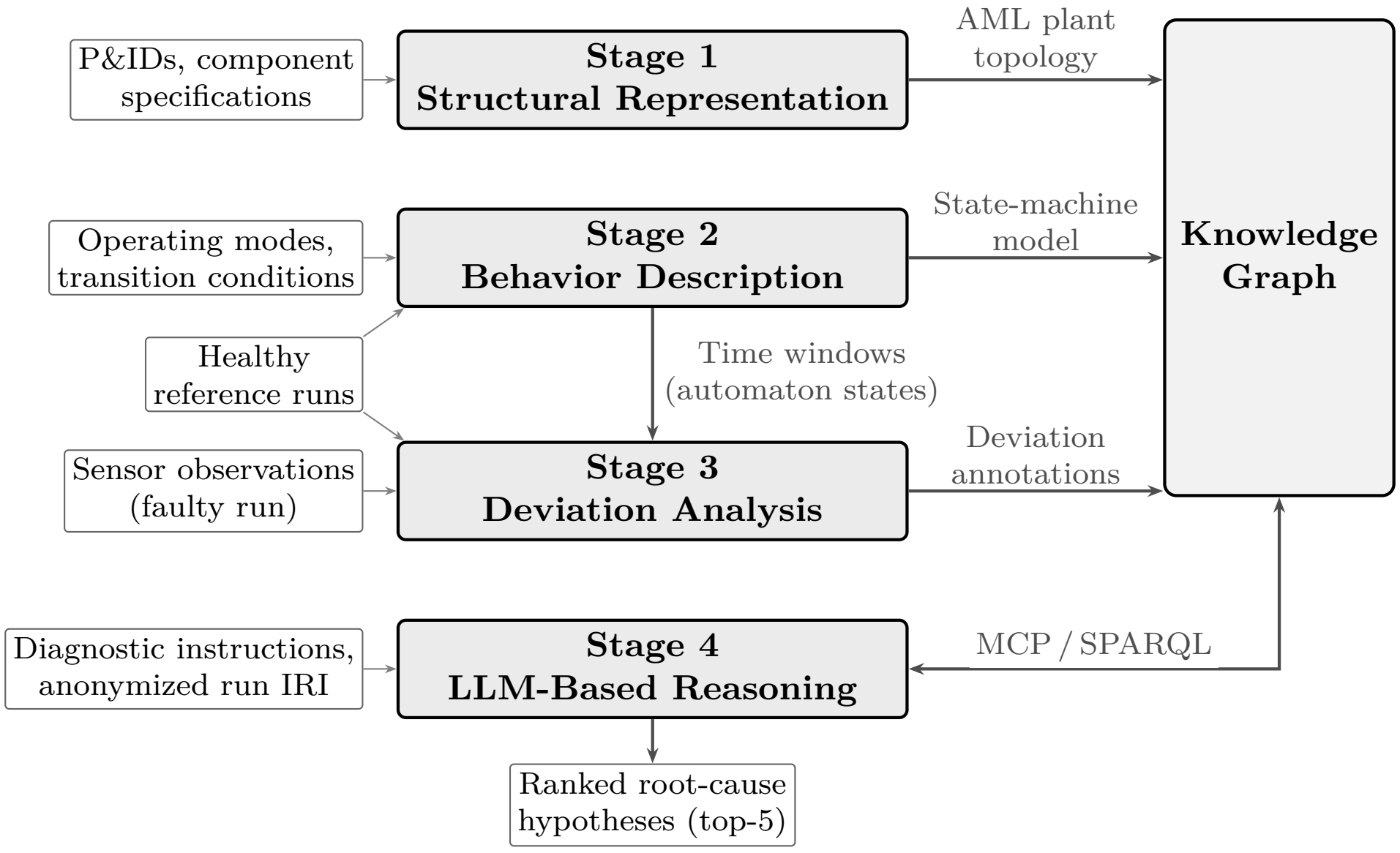

Figure~\ref{fig:approach-overview} summarizes the resulting pipeline: Stages~1 and~2 build the structural and behavioral parts of the knowledge graph (Section~\ref{subsec:information_model}), Stage~3 populates it with severity-scored deviation annotations (Section~\ref{subsec:DeviationAnalysis}), and Stage~4 performs the LLM-based diagnosis by querying the graph through the MCP server (Section~\ref{subsec:llm-diagnosis}).

\subsection{Information Model} \label{subsec:information_model}
The physical plant is modeled using AutomationML and SOSA/SSN. AutomationML describes the plant's physical structure: components such as tanks, valves, pumps, and pipes are represented as InternalElements, their types are defined via SystemUnitClasses and RoleClasses, and physical connections between components are modeled as InternalLinks. To make this structural information available within the knowledge graph, the automatic conversion to RDF/OWL introduced in~\cite{Westermann2025} is applied.

SOSA/SSN complements this structural description by specifying the measurement and actuation infrastructure: each sensor is linked to the observable property it measures (e.g.,\ a level sensor observing tank fill level), and each actuator is linked to the property it affects (e.g.,\ a valve controlling flow rate). The properties described by SOSA/SSN, \textit{sosa:ObservableProperty} and \textit{sosa:ActuableProperty}, correspond to Attributes of InternalElements in the AutomationML model, establishing a direct chain from measurement and actuation to plant topology. Crucially, the variables of the state vector in the learned timed automaton \cite{Westermann2023} correspond directly to these sensors and actuators. This correspondence forms the link between the abstract behavioral model and the physical plant.

Beyond the static linkage between state variables and physical components, the temporal evolution of sensor and actuator values within each discrete state of the timed automaton must also be captured formally. To this end, the behavioral values of the measurement and actuation signals described in the property states are expressed using the OpenMath ontology~\cite{openmath_rdf}. OpenMath provides a standardized, machine-readable representation of mathematical objects and expressions, organized in Content Dictionaries that define symbols together with their formal semantics. By referencing these symbols, arbitrary mathematical expressions,  ranging from constants and linear functions to piecewise-defined or transcendental descriptions, can be attached to property states without ambiguity regarding their interpretation. This makes it possible to describe the temporal trajectory of a measurement or actuation value \emph{during} a state, rather than being restricted to its value at state entry or exit.

\subsection{Deviation Analysis} \label{subsec:DeviationAnalysis}
The deviation analysis transforms raw sensor and actuator recordings from a potentially faulty run into a structured, qualitative description of \emph{how} and \emph{where} the observed behavior differs from the expected healthy behavior.
A reference profile for each signal is obtained by computing the pointwise mean across a set of fault-free runs. The residual between a faulty observation and this reference is normalized to the healthy sensor range, yielding a dimensionless percentage comparable across signals with different physical units and dynamic ranges. Rather than aggregating over the full run, the residual is segmented by the discrete states of the learned timed automaton. Each automaton state defines a time window within which the residual is analyzed independently, so that deviations in a specific operating phase are not masked by quiescent periods elsewhere.

Within each state-defined time window, the residual is summarized by its mean, standard deviation, extrema, linear slope, and zero-crossing count. A rule-based classifier, implemented as a Python script, maps these features to qualitative deviation patterns (offset, noise, drift, step, transient, oscillation, dropout, saturation), each accompanied by a severity score on a $[0,100]$ scale derived from the dominant residual magnitude. Findings below a configurable noise floor are suppressed.

The per-state deviation summaries are added to the knowledge graph as annotation nodes. A run node with a randomized identifier links via \texttt{ta:hasObservation} to observation nodes, each carrying the residual statistics, the qualitative deviation pattern, and the severity score for one automaton state as an \texttt{rdfs:comment} literal; the observation links via \texttt{ta:correspondsToState} to its automaton state, from which the property-state and AutomationML subgraphs reach the physical components.

\subsection{LLM-based Diagnosis} \label{subsec:llm-diagnosis}

The diagnostic step is performed by a LLM that interacts with the knowledge graph through the MCP server connected to the GraphDB SPARQL endpoint. This architecture decouples the reasoning component from the data layer: the LLM does not receive the graph contents as part of its prompt context, but instead issues SPARQL queries on demand and processes the results incrementally. The MCP interface exposes the full graph, comprising plant topology, automaton structure, and deviation annotations, without requiring the model to be trained on the specific plant or fault catalog.

Each diagnostic session is initialized with a single entry point: the Internationalized Resource Identifier (IRI) of an anonymized run node, with randomized identifiers preventing the fault type from being inferred from naming conventions. Guided by structured instructions, the agent works outward from the deviation data toward the physical plant model. It retrieves the per-state deviation summaries via \texttt{ta:hasObservation}, follows \texttt{ta:correspondsToState} links to identify which automaton states exhibit anomalous behavior, and traverses the property-state, AutomationML, and SOSA/SSN subgraphs to map affected signals to their corresponding physical components. From this combined view of deviation patterns and plant topology, the agent formulates a ranked list of root-cause hypotheses and attempts to discriminate between them by checking whether the observed deviations are consistent with the physical propagation paths encoded in the topology. A pump leakage, for instance, should manifest as correlated pressure and flow deviations downstream of the pump, whereas a sensor fault should affect only the reading of the failed sensor.

\section{Validation}\label{sec:validation}
The proposed approach has been evaluated on a simulated aircraft engine fuel system. Similar to a maintenance test bench, the simulated system is driven through a series of well-defined operating phases. Nine distinct fault scenarios were injected independently, each affecting a single component or signal path. For each scenario, multiple independent simulation runs have been recorded and subjected to the deviation analysis described in Section~\ref{subsec:DeviationAnalysis}. The resulting annotations were loaded into the knowledge graph alongside the structural and behavioral models, and the diagnostic agent was tasked with identifying the root cause from the per-state deviation summaries alone, without prior knowledge of existing fault types or which one was injected.
The complete simulation dataset, including all fault scenarios and healthy reference, was released as an open benchmark 
\footnote{\url{https://github.com/Elix96J/Avionic_Main_Fuel_Pump_Simulation_and_Fault-Diagnosis_Benchmark}}.

\subsection{Use Case} \label{subsec:use_case}
The fuel system under study represents a generic main engine fuel pump configuration typical of civil aviation applications. In modern aircraft, the engine fuel system is a safety-critical subsystem responsible for delivering precisely metered fuel from the aircraft tanks to the combustion chamber. A malfunction in any of its components (e.g., pump, valves) can lead to thrust loss, engine surge or, in extreme cases, in-flight shutdown. Early diagnosis of faults in this system is therefore essential for flight safety. The simulation setup is based on \cite{Janzen2026AvionicFuelPump}, which also specifies a throttle signal profile covering the full operating range of the fuel metering unit and a bypass flow partitioning methodology that dimensions the flow distribution between the engine and bypass branches. 

As Eaton is one of the major manufacturers of aircraft hydraulic pumps, the pump is modeled and parametrized with the provided characteristics \cite{eaton_main_engine_fuel_pump}. 
Following the configuration of \cite{Janzen2026AvionicFuelPump}, the simulation setup consists of a pressurized tank simulating the boost stage, a fixed-displacement main gear pump, a bypass valve for pressure regulation, a pressure relief valve (PRV) protecting against overpressurization, a fuel metering unit (FMU) controlled by a piecewise linear throttle signal that covers the full operating range of the engine, and injector nozzles in front of the combustion chamber. The fluid is modeled with the material properties of kerosene. A detailed specification of all component parameters is provided in \cite{Janzen2026AvionicFuelPump}.

Nine single-component faults are injected, each affecting exactly one of seven components \cite{Janzen2026AvionicFuelPump}: Fault $f_1$ superimposes white noise on the motor drive. Faults $f_2$ and $f_3$ are dropouts of the FMU pressure sensor $p_\mathrm{FMU}$ and of the engine flow sensor $Q_\mathrm{Engine1}$, respectively. Faults $f_4$ and $f_5$ both affect the main gear pump, the first as internal leakage and the second as a change in volumetric displacement. Fault $f_6$ introduces leakage in the pressure relief valve, while $f_7$ and $f_8$ misposition the metering orifice of the fuel metering unit and of the bypass valve. Fault $f_9$ raises the boost pressure supplied by the reservoir above its nominal value. Faults $f_4$ and $f_5$ therefore share a component while differing in mechanism, as do $f_2$ and $f_3$ within the sensor system, which makes component localization and mechanism classification separable in the evaluation that follows.

\begin{figure*}[!t]
  \centering
  \begin{subfigure}[t]{0.3\textwidth}
    \caption*{(i)}
    \includegraphics[width=\linewidth]{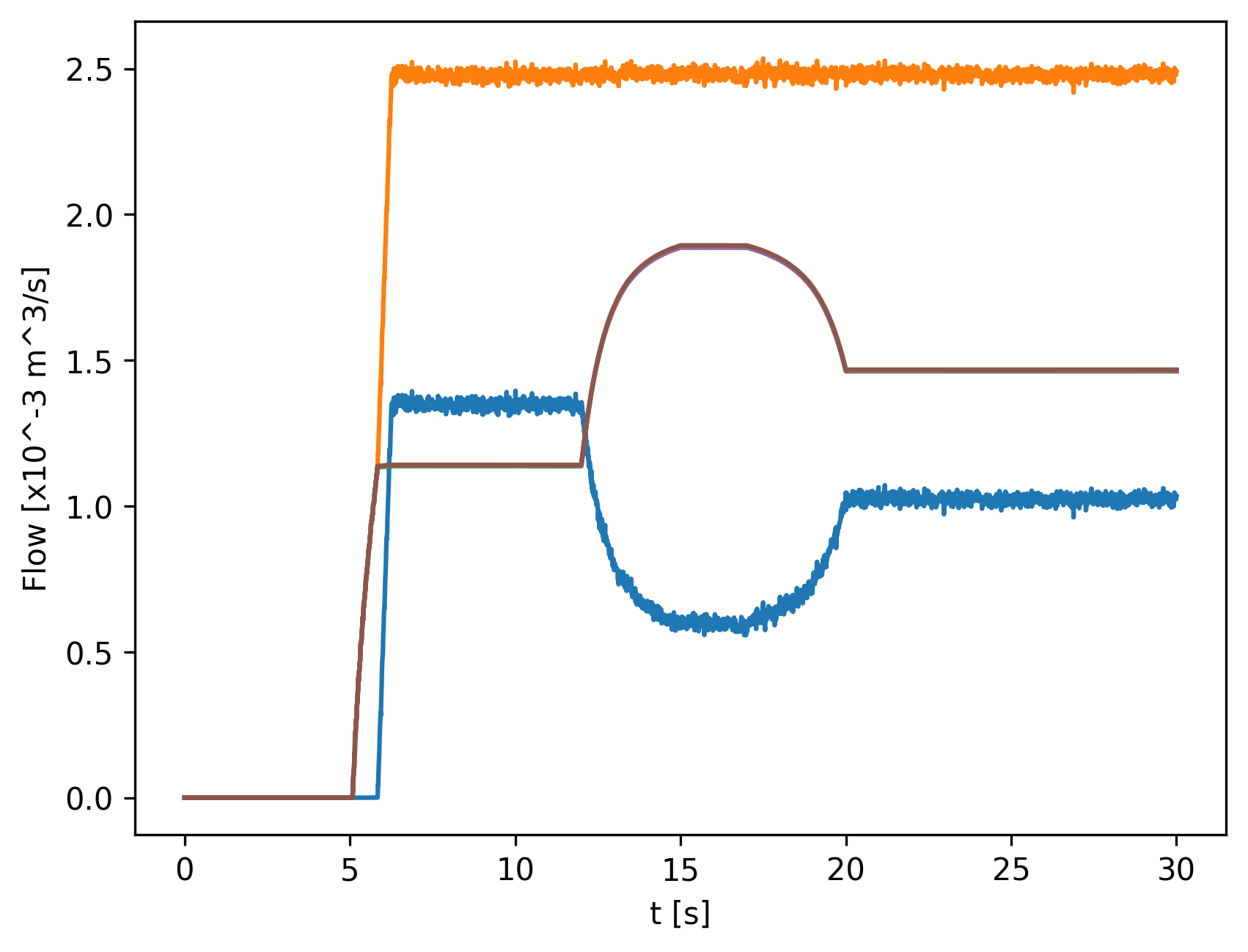}
    \includegraphics[width=\linewidth]{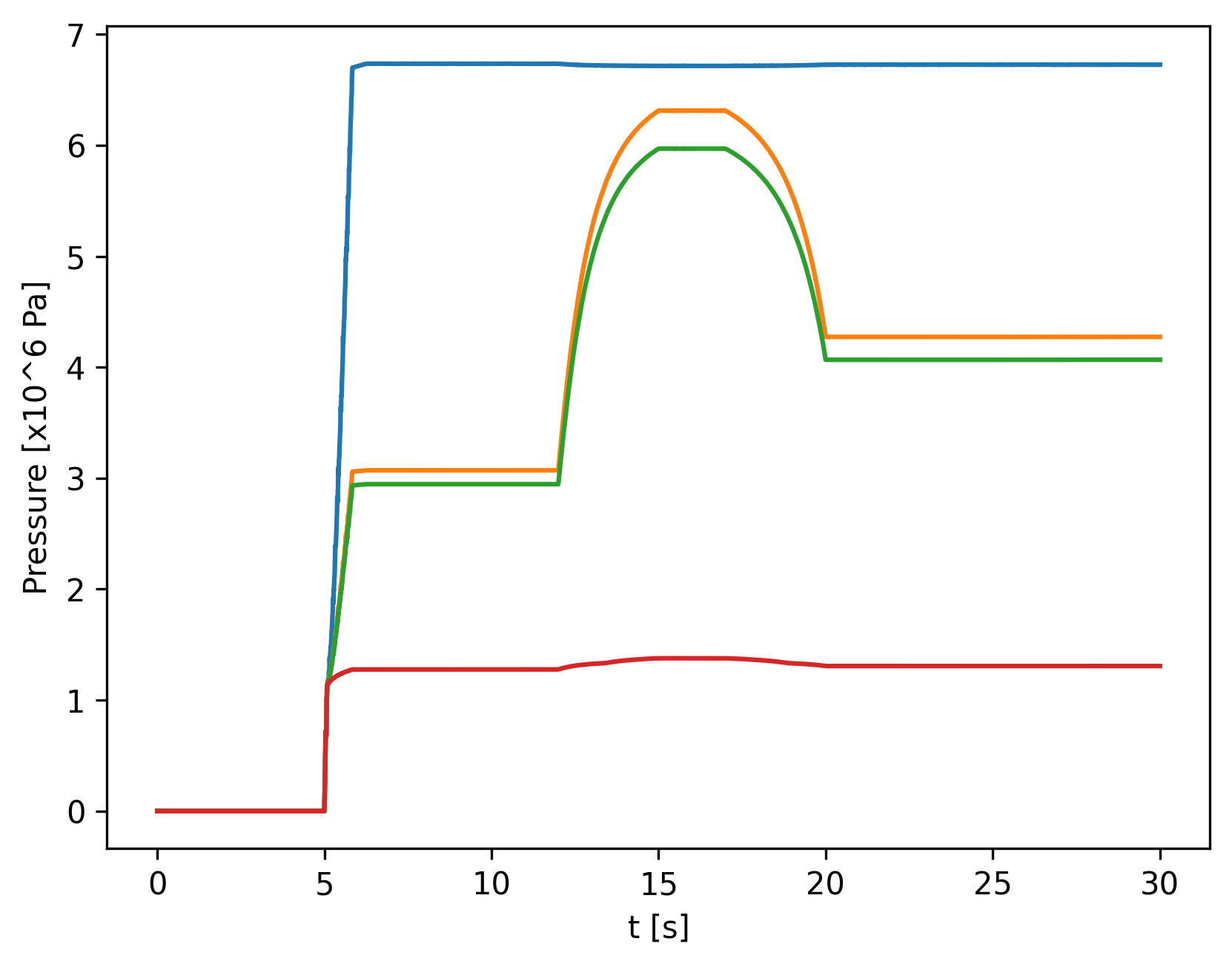}
  \end{subfigure}\hfill
  \begin{subfigure}[t]{0.3\textwidth}
    \caption*{(ii)}
    \includegraphics[width=\linewidth]{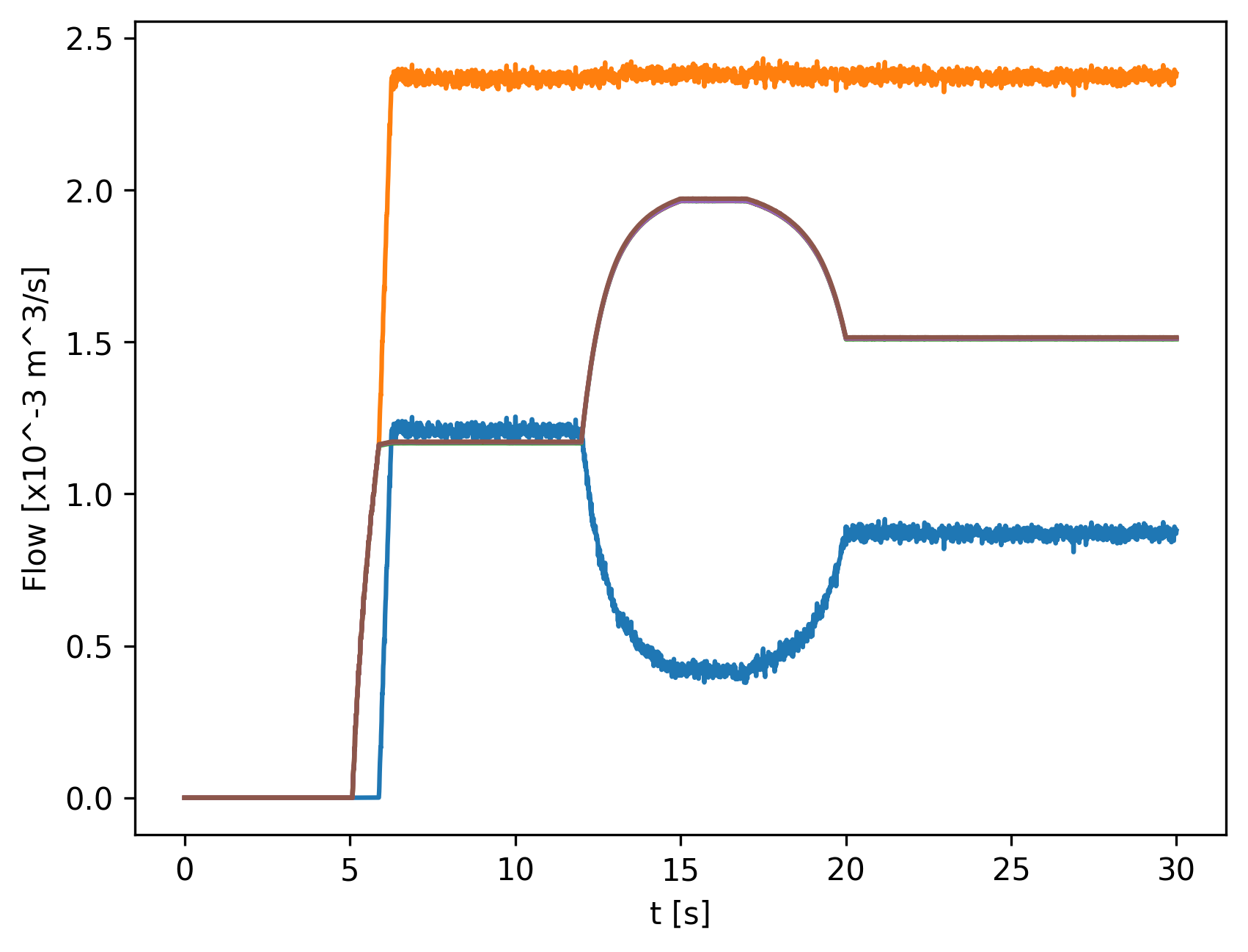}
    \includegraphics[width=\linewidth]{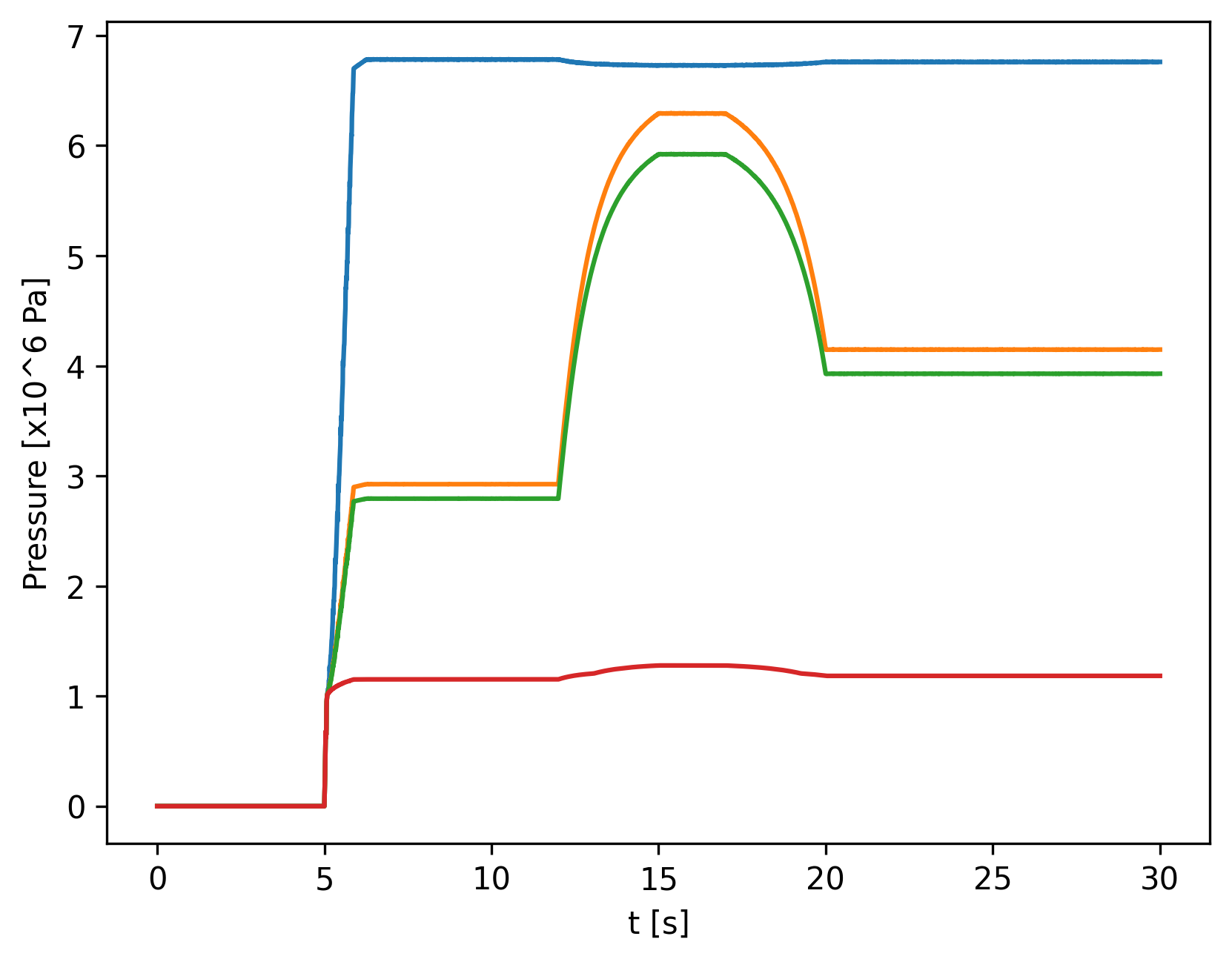}
  \end{subfigure}\hfill
  \begin{subfigure}[t]{0.3\textwidth}
    \caption*{(iii)}
    \includegraphics[width=\linewidth]{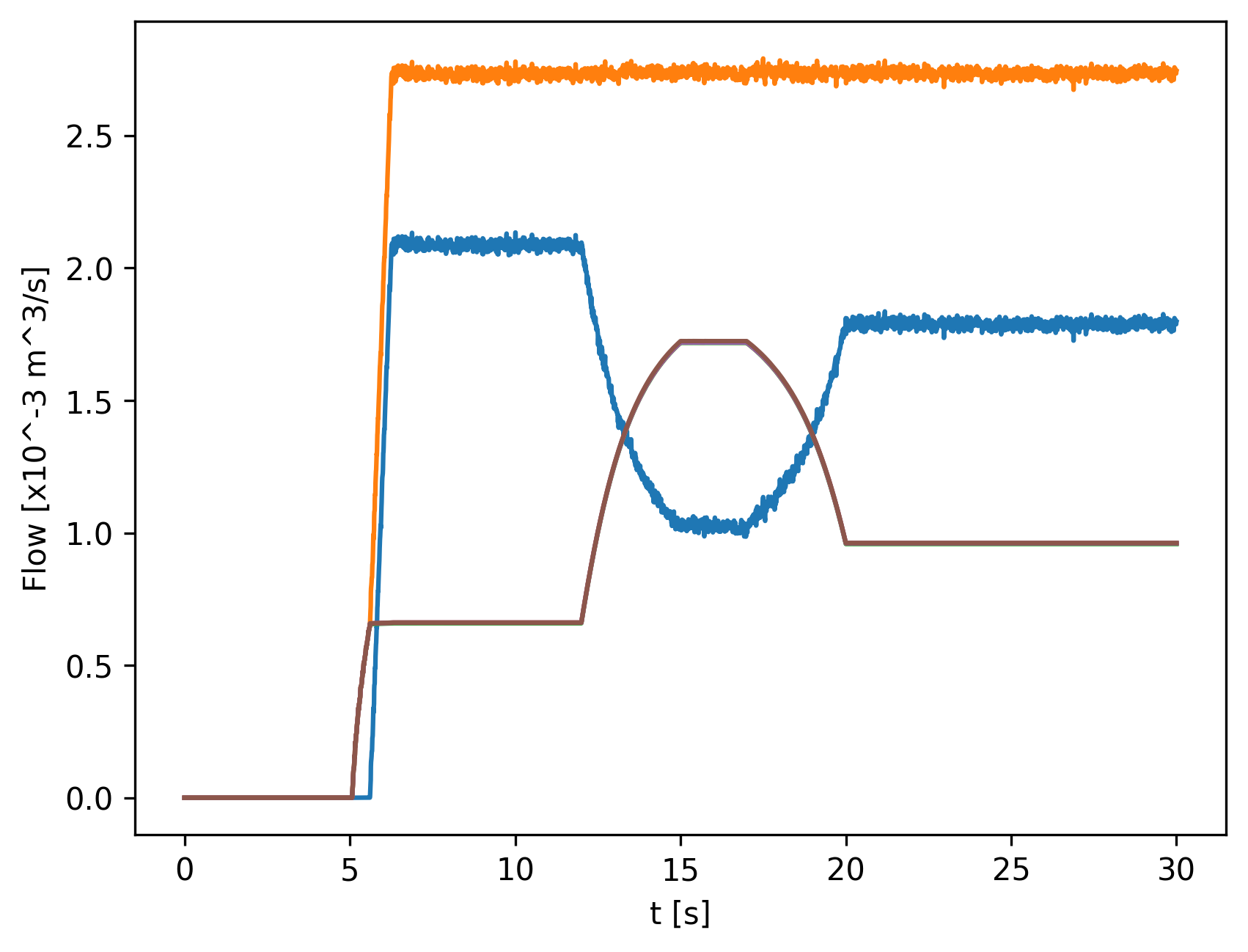}
    \includegraphics[width=\linewidth]{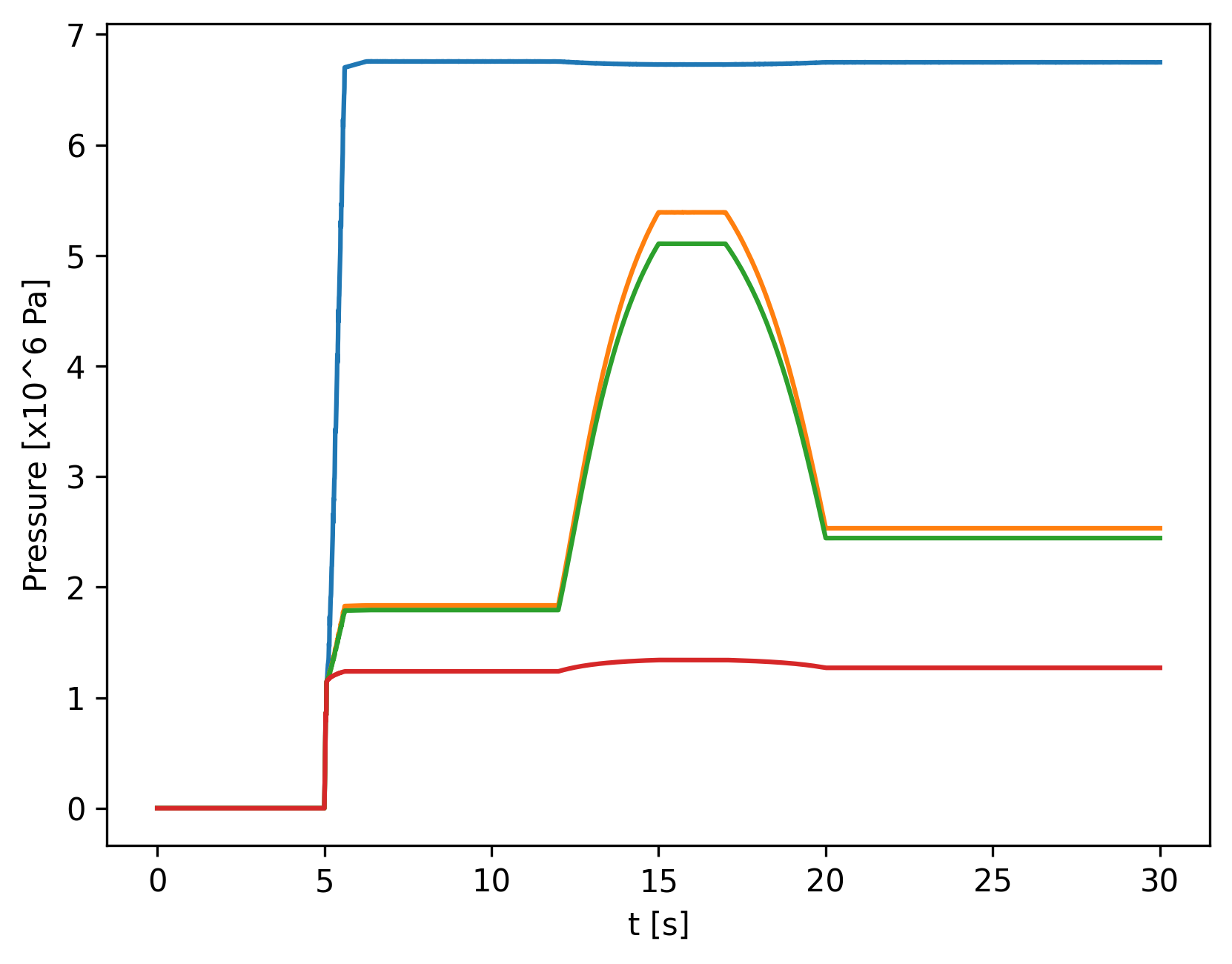}
  \end{subfigure}
  \caption{Time-series signals of the healthy run (i) and two faulty runs (ii, iii). Top row: flow rates of the pump (orange), the combustion engine (brown), and the bypass (blue). Bottom row: pressures at the pump (blue), the fuel metering unit (orange), the shut-off valve (green), and the combustion engine (red). Reproduced from prior \cite{Janzen2026AvionicFuelPump}.}
  
    \label{fig:flow_pressure_plots}
\end{figure*}

\subsection{Experimental Setup}\label{subsec:experimental_setup}
Figure~\ref{fig:flow_pressure_plots} shows the recorded flow and pressure signals for a healthy reference run alongside two faulty runs. The fixed test sequence drives the system through a startup phase, a throttle ramp, a high-load plateau and a return to part load, and these phases are the operating states that the learned timed automaton segments the residual into.
To evaluate the diagnostic capability of the approach under realistic conditions, the experimental setup is designed to prevent the diagnostic agent from exploiting any information beyond what is available through the knowledge graph. Each of the nine fault scenarios is simulated across 5 independent runs, yielding a total of 45 faulty runs. The hypothesis space available to the agent comprises 21 candidates, namely the 17 components represented in the plant model and four system-level categories that the agent proposed in the course of the experiments, specifically system contamination, system-wide leakage, multiple sensor failure, and wiring or electrical faults. Uniform random ranking over this space yields an expected top-1 accuracy of 4.8\% and an expected top-5 accuracy of 23.8\%, which serve as the chance-level reference for the reported values. All runs were assigned randomized three-digit identifiers with no systematic relation to the underlying fault class, and no edges in the knowledge graph connecting same-class runs. The agent, therefore, cannot cluster or compare runs during a diagnostic session and must derive its conclusions solely from the deviation annotations and plant model associated with a single run.

Each run is diagnosed in an isolated session following the procedure in Section~\ref{subsec:llm-diagnosis}, returning up to five ranked root-cause hypotheses. All experiments use the LLM gemini-2.5-pro with identical diagnostic instructions.

The agent's hypotheses are compared against the known ground truth injected during simulation. Since the agent reasons in natural language, its formulations may differ from the exact fault labels used in the ground truth while still being diagnostically correct. For instance, a hypothesis stating that a PRV has falsely opened is considered physically related to the ground truth of a leaking closed relief valve. As both identify the same component and the same physical effect, this is considered a correct diagnosis, but an incorrect fault type, which is tracked separately. This semantic matching is performed manually to account for such paraphrases. Diagnostic performance is evaluated using the root-cause accuracy and fault-type classification metrics defined in Section~III-C, with top-$k$ accuracy reported for $k \in \{1, 3, 5\}$.

\subsection{Results} \label{subsec:results}

\begin{table}[!b]
    \centering
    \caption{Diagnosis results per fault type across five independent simulation runs. Each cell reports the rank position at which the correct root cause appears in the agent's top-five hypothesis list, followed by an indication of whether the fault type was correctly classified ($\top$) or not ($\bot$). A dash (\textemdash) indicates that the correct root cause did not appear within the top five hypotheses. A rank of~1 combined with $\bot$ indicates that the agent correctly identified the affected component as its top hypothesis but attributed an incorrect failure mechanism, for example, diagnosing reduced pump displacement when the true fault is internal pump leakage, both of which produce similar downstream pressure and flow deviations.}
    \label{tab:diagnosis_results}
    \begin{tabular}{l r@{\ }l r@{\ }l r@{\ }l r@{\ }l r@{\ }l}
        \toprule
        $f$ fault type
        & \multicolumn{2}{c}{Run$_1$}
        & \multicolumn{2}{c}{Run$_2$}
        & \multicolumn{2}{c}{Run$_3$}
        & \multicolumn{2}{c}{Run$_4$}
        & \multicolumn{2}{c}{Run$_5$} \\
        \midrule
        1 White noise
                        & \textemdash & $\bot$ & \textemdash & $\bot$ & \textemdash & $\bot$ & 5 & $\top$ & \textemdash & $\bot$ \\
        2 Sensor drop $p_\mathrm{FMU}$
                        & 1 & $\top$ & 2 & $\top$ & 1 & $\top$ & 1 & $\top$ & 1 & $\top$ \\
        3 Sensor drop $Q_\mathrm{Engine1}$
                        & 2 & $\top$ & 4 & $\top$ & 3 & $\top$ & 4 & $\top$ & 5 & $\top$ \\
        4 Pump leakage
                        & 1 & $\bot$ & 1 & $\bot$ & 1 & $\bot$ & 1 & $\bot$ & 1 & $\bot$ \\
        5 Pump displacement
                        & 2 & $\bot$ & 2 & $\bot$ & 4 & $\bot$ & 3 & $\bot$ & 4 & $\bot$ \\
        6 PRV leakage
                        & \textemdash & $\bot$ & \textemdash & $\bot$ & 3 & $\bot$ & 3 & $\bot$ & \textemdash & $\bot$ \\
        7 FMU orifice fault
                        & 1 & $\bot$ & 1 & $\bot$ & 1 & $\bot$ & 1 & $\bot$ & 1 & $\bot$ \\
        8 Bypass orifice fault
                        & \textemdash & $\bot$ & \textemdash & $\bot$ & 1 & $\bot$ & \textemdash & $\bot$ & \textemdash & $\bot$ \\
        9 High boost pressure
                        & 1 & $\bot$ & 1 & $\bot$ & 1 & $\bot$ & 1 & $\bot$ & 1 & $\bot$ \\
        \bottomrule
    \end{tabular}
\end{table}

Table~\ref{tab:diagnosis_results} summarizes the diagnostic results for all nine fault scenarios. For each fault and evaluated run, the table reports the rank position at which the correct root cause appeared in the agent's hypothesis list and whether the fault type was correctly classified. Across all evaluated runs, the model achieves a top-1 accuracy of $44\%$, a top-3 accuracy of $62\%$, and a top-5 accuracy of $76\%$. The correct fault type was identified in $24\%$ of all runs, which corresponds to $32\%$ of those cases in which the correct root cause appeared within the top five hypotheses at all. The complete set of diagnostic transcripts, including the deviation descriptions provided to the agent, the SPARQL queries issued during each session, and the full natural-language outputs, is published as supplementary material \footnote{\url{https://github.com/franzck/Avionic_Main_Fuel_Pump_LLM_Fault-Diagnosis}}.

The most striking pattern in the results is the high degree of consistency within each fault scenario: for the majority of faults, the model either correctly localizes the root cause across all evaluated runs or fails consistently. This binary behavior suggests that diagnostic success may be primarily determined by the information content of the deviation annotations rather than by stochastic variation between model invocations. When the deviation pattern produced by a fault appears sufficiently distinctive to implicate a specific component through the plant topology, the model tends to converge on the correct hypothesis across runs. Conversely, when the deviation signature is diffuse or can plausibly be explained by multiple components along the same flow path, the model does not appear to reliably identify the true root cause.

Sensor dropout faults (faults $f_2$ and $f_3$) exemplify the favorable case. A sensor dropout produces a localized signal anomaly that does not propagate to physically connected components, which likely makes it structurally distinguishable from process faults. The model identifies the affected sensor and correctly classifies the fault type as a sensor failure in the vast majority of runs. The FMU pressure sensor dropout ($f_2$) is ranked at position one in four of five runs, while the engine flow sensor dropout ($f_3$) appears at varying but still successful ranks, possibly reflecting the slightly more complex topology downstream of the engine branch.

For several fault scenarios, the model consistently identifies the correct component but attributes an incorrect failure mechanism. Pump leakage ($f_4$), FMU orifice misposition ($f_7$), and elevated boost pressure ($f_9$) all achieve high top-1 accuracy, yet the fault type is wrong in every run. This implies that the model can trace deviation patterns to the affected subsystem through the topological links in the knowledge graph, but lacks the domain-specific knowledge to distinguish between failure modes that produce similar deviation signatures, or the LLM simply can not name certain failure modes.

The white noise fault ($f_1$) represents the most challenging scenario. The disturbance originates at the drive and propagates through every downstream signal, producing diffuse statistical deviations across multiple states that do not implicate any single component through the plant topology. Consequently, diagnostic accuracy remains low, although in an isolated run the correct fault type is recognized.

PRV leakage ($f_6$) shows the same dissociation: in two of five runs the model ranks the relief valve at position three but describes it as stuck open rather than leaking, and in the remaining runs the valve is absent from the top five, indicating that even this partial success is not robust.

The bypass orifice fault ($f_8$) yields the lowest overall diagnostic performance. The bypass valve operates in a pressure-regulating mode in which its opening area adjusts dynamically to maintain the discharge-to-inlet pressure differential. A partial orifice obstruction shifts this regulation point, producing deviations that are distributed across multiple signals and operating phases. The resulting deviation pattern does not appear to be dominated by a single component, and the model distributes its hypotheses across several candidates without consistently ranking the bypass valve among them.

In summary, the proposed architecture achieves a correct root cause diagnosis in $76\%$ of all runs within the top five hypotheses, against a chance level of $23.8\%$, of which $32\%$ also identify the exact physical failure mechanism. 
The latter are almost entirely the ten runs of the two sensor dropout faults, whereas the mechanism is misclassified in every run of $f_4$ to $f_9$ and replaced by a related yet imprecise description, such as a stuck-open condition attributed to a valve that is in fact leaking. The model, therefore, appears capable of causal reasoning through the plant topology but struggles to discriminate between physically similar failure modes. The consistency of results across runs of the same fault implies that both diagnostic performance and the remaining imprecision are primarily determined by the quality of the structured deviation input and the expressiveness of the knowledge graph, rather than by the stochastic behavior of the LLM itself.

\section{Conclusion}\label{sec:conclusion}

This paper presented a hybrid architecture for CPS diagnosis that decouples structured symptom extraction from natural-language reasoning. A timed automaton and deviation analysis produce severity-scored findings anchored in a knowledge graph combining AutomationML plant topology, SOSA/SSN observation semantics, and behavioral state descriptions, which the LLM accesses exclusively through an MCP server via SPARQL queries on demand. Crucially, the model received no training data from previous fault scenarios and no examples of prior diagnoses, operating solely on the plant model and the deviation data of a single run, which makes the approach zero-shot. The evaluation on a simulated aircraft engine fuel system with nine fault scenarios showed that the architecture achieved a correct root-cause diagnosis in $76\%$ of runs within the top five hypotheses, against a chance level of $23.8\%$, while identifying the exact physical failure mechanism in $32\%$ of these cases, essentially only for the two sensor dropout faults. The consistency of outcomes across runs suggests that performance is driven primarily by the information content of deviation annotations and the expressiveness of the knowledge graph rather than by stochastic variation in the model's behavior.

The evaluation is limited to a single simulated use case with nine single-component fault scenarios and five runs each on one LLM, leaving multi-fault cascading or intermittent scenarios as well as model-specific effects unexamined. The approach further depends on a sufficiently complete plant model, healthy reference runs, and a hand-tuned deviation classifier, while the manual semantic matching of hypotheses against ground truth introduces evaluator subjectivity into the reported metrics.

Future work will enrich the knowledge graph with fine-grained failure-mode descriptions and domain-specific fault taxonomies to improve mechanism classification without architectural changes. 
A comparison against embedding the graph directly into the prompt would quantify what the MCP-based access contributes.

\section*{Acknowledgment}
This research article is funded by dtec.bw – Digitalization and Technology Research Center of the Bundeswehr as part of the project \textit{ProMoDi}. dtec.bw is funded by the European Union – NextGenerationEU.

\bibliographystyle{IEEEtran}
\bibliography{references}

@inproceedings{Vranje2025,
  author    = {Vranje{\v{s}}, Daniel and Niggemann, Oliver},
  title     = {On the Impact of Instance- and Type-Level Modeling on Neural Network-Based Anomaly Detection for Cyber-Physical Systems},
  booktitle = {2025 IEEE 30th Int. Conf. Emerg. Technol. Factory Autom.},
  pages     = {1--8},
  year      = {2025},
  doi       = {10.1109/ETFA65518.2025.11205707}
}

@misc{eaton_main_engine_fuel_pump,
  author = {{Eaton Corporation}},
  title  = {Main Gear Fuel Pump},
  year   = {2008},
  url    = {https://www.eaton.com/content/dam/eaton/products/pumps/aerospace-fuel-pumps/documents/eaton-main-gear-fuel-pump-brochure-tf600-52\_en-us.pdf}
}

@article{Jang2025,
  author  = {Jang, Kyojin and Pilario, Karl Ezra Salgado and Lee, Nayoung and Moon, Il and Na, Jonggeol},
  title   = {Explainable Artificial Intelligence for Fault Diagnosis of Industrial Processes},
  journal = {IEEE Trans. Ind. Informat.},
  volume  = {21},
  number  = {1},
  pages   = {4--11},
  year    = {2025}
}

@article{Herwig2025,
  author  = {Herwig, N. and Borghesani, P. and Smith, W. and Peng, Z.},
  title   = {Signal Processing- and Physics-Informed Neural Network for Explainable Bearing Condition Monitoring},
  journal = {Mech. Syst. Signal Process.},
  volume  = {235},
  pages   = {112925},
  year    = {2025}
}

@article{Rajaoarisoa2025,
  author  = {Rajaoarisoa, Lala and Randrianandraina, Raubertin and Nalepa, Grzegorz J and Gama, Jo{\~a}o},
  title   = {Decision-Making Systems Improvement Based on Explainable Artificial Intelligence Approaches for Predictive Maintenance},
  journal = {Eng. Appl. Artif. Intell.},
  volume  = {139},
    number = {109601},
  year    = {2025}
}

@article{Liu2024,
  author  = {Liu, Peifeng and Qian, Lu and Zhao, Xingwei and Tao, Bo},
  title   = {Joint Knowledge Graph and Large Language Model for Fault Diagnosis and Its Application in Aviation Assembly},
  journal = {IEEE Trans. Ind. Informat.},
  volume  = {20},
  number  = {6},
  pages   = {8160--8169},
  year    = {2024}
}

@article{ElBouzaidiTiali2025,
  author  = {El Bouzaidi Tiali, Bouthayna and Amari, Said},
  title   = {Modeling and Modular Detection of Time Attacks in Cyber--Physical Systems Based on Timed Automata with Guards and Dioid Algebra},
  journal = {Comput. Secur.},
  volume  = {157},
  pages   = {104535},
  year    = {2025}
}

@article{Gao2023,
  author  = {Gao, C. and Lefebvre, D. and Seatzu, C. and Li, Z. and Giua, A.},
  title   = {Fault Diagnosis of Timed Discrete Event Systems},
  journal = {IFAC-PapersOnLine},
  volume  = {56},
  number  = {2},
  pages   = {9612--9617},
  year    = {2023}
}

@article{Ji2023,
  author  = {Ji, Ziwei and Lee, Nayeon and Frieske, Rita and Yu, Tiezheng and Su, Dan and Xu, Yan and Ishii, Etsuko and Bang, Ye Jin and Madotto, Andrea and Fung, Pascale},
  title   = {Survey of Hallucination in Natural Language Generation},
  journal = {ACM Comput. Surv.},
  volume  = {55},
  number  = {12},
  pages   = {248:1--248:38},
  year    = {2023}
}

@article{Huang2025,
  author  = {Huang, Lei and Yu, Weijiang and Ma, Weitao and Zhong, Weihong and Feng, Zhangyin and Wang, Haotian and Chen, Qianglong and Peng, Weihua and Feng, Xiaocheng and Qin, Bing and Liu, Ting},
  title   = {A Survey on Hallucination in Large Language Models},
  journal = {ACM Trans. Inf. Syst.},
  volume  = {43},
  number  = {2},
  pages   = {42:1--42:55},
  year    = {2025}
}

@inproceedings{Jin2024,
  author    = {Jin, Ming and Zhang, Yifan and Chen, Wei and Zhang, Kexin and Liang, Yuxuan and Yang, Bin and Wang, Jindong and Pan, Shirui and Wen, Qingsong},
  title     = {Position: What Can Large Language Models Tell Us about Time Series Analysis},
  booktitle = {Proc. Int. Conf. Mach. Learn.},
  volume    = {235},
  pages     = {22260--22276},
  year      = {2024}
}

@inproceedings{Zhang2024,
  author    = {Zhang, Xiyuan and Chowdhury, Ranak Roy and Gupta, Rajesh K. and Shang, Jingbo},
  title     = {Large Language Models for Time Series: A Survey},
  booktitle = {Proc. Int. Joint Conf. Artif. Intell.},
  pages     = {8335--8343},
  year      = {2024}
}

@inproceedings{He2024,
  author    = {He, Xiaoxin and Tian, Yijun and Sun, Yifei and Chawla, Nitesh V. and Laurent, Thomas and LeCun, Yann and Bresson, Xavier and Hooi, Bryan},
  title     = {{G-Retriever}: Retrieval-Augmented Generation for Textual Graph Understanding and Question Answering},
  booktitle = {Adv. Neural Inf. Process. Syst.},
  volume = {37},
  pages = {132876--132907},
  year      = {2024}
}

@inproceedings{Luo2024,
  author    = {Luo, Linhao and Li, Yuan-Fang and Haffari, Gholamreza and Pan, Shirui},
  title     = {Reasoning on Graphs: Faithful and Interpretable Large Language Model Reasoning},
  booktitle = {Int. Conf. Learn. Represent.},
  year      = {2024}
}

@article{Goncalves.2019,
  author  = {Gon{\c{c}}alves, Eder Mateus Nunes and Freitas, Alvaro and Botelho, Silvia},
  title   = {An {AutomationML} Based Ontology for Sensor Fusion in Industrial Plants},
  journal = {Sensors},
  volume  = {19},
  number  = {6},
  pages   = {1311},
  year    = {2019},
  doi     = {10.3390/s19061311}
}

@ARTICLE{Westermann2025,
  author={Westermann, Tom and Ramonat, Malte and Hujer, Johannes and Gehlhoff, Felix and Fay, Alexander},
  journal={IEEE Open J. Ind. Electron. Soc.}, 
  title={Automatic Mapping of {AutomationML} Files to Ontologies for Graph Queries and Validation}, 
  year={2026},
  volume={7},
  number={},
  pages={589-607},
  }

@INPROCEEDINGS{Westermann2023,
  author={Westermann, Tom and Gill, Milapji Singh and Fay, Alexander},
  booktitle={IECON 2023- 49th Annual Conference of the IEEE Industrial Electronics Society}, 
  title={Representing Timed Automata and Timing Anomalies of Cyber-Physical Production Systems in Knowledge Graphs}, 
  year={2023},
  volume={},
  number={},
  pages={1-7},
  doi={10.1109/IECON51785.2023.10312156}}

@article{christopher2024critical,
  author  = {Christopher, Cody James and Grastien, Alban},
  title   = {Critical Observations in Model-Based Diagnosis},
  journal = {Artif. Intell.},
  volume  = {331},
  pages   = {104116},
  year    = {2024}
}

@inproceedings{diedrich2024learningSD,
  author    = {Diedrich, Alexander and Moddemann, Lukas and Niggemann, Oliver},
  title     = {Learning System Descriptions for Cyber-Physical Systems},
  booktitle = {Proc. 12th IFAC Symp. Fault Detection, Supervision Saf. Tech. Process.},
  journal = {IFAC-PapersOnLine},
    volume = {58},
    number = {4},
    pages = {628-633},
  year      = {2024}
}

@inproceedings{maier2014online,
  author    = {Maier, Alexander},
  title     = {Online Passive Learning of Timed Automata for Cyber-Physical Production Systems},
  booktitle = {2014 IEEE 12th Int. Conf. Ind. Inform.},
  pages     = {60--66},
  year      = {2014}
}

@article{Vitale2026,
  author  = {Vitale, Francesco and Dall'Ora, Nicola and Gaiardelli, Sebastiano and Fraccaroli, Enrico and Mazzocca, Nicola and Fummi, Franco},
  title   = {Process Mining-Driven Modeling and Simulation to Enhance Fault Diagnosis in Cyber--Physical Systems},
  journal = {J. Manuf. Syst.},
  volume  = {84},
  pages   = {189--206},
  year    = {2026}
}

@article{Basile2022,
  author  = {Basile, Francesco and Ferrara, Luigi},
  title   = {Residuals-Based Fault Diagnosis of Industrial Automation Systems Using Timed and Untimed Interpreted Petri Nets},
  journal = {Control Eng. Pract.},
  volume  = {129},
  pages   = {105361},
  year    = {2022}
}

@article{Wang2025,
  author  = {Wang, Feng and Zhang, Xizhen and Tang, Rui and Jiang, Jiading},
  title   = {{WT-Fault-LLM}: Knowledge Graph Enhanced Large Model for Wind-Turbine Faults},
  journal = {Procedia Comput. Sci.},
  volume  = {266},
  pages   = {385--390},
  year    = {2025}
}

@article{Xu2026,
  author  = {Xu, Jiamin and Xu, Zixuan and Jiang, Zhaohui and Chen, Zhiwen and Luo, Hao and Wang, Yalin and Gui, Weihua},
  title   = {Labeling-Free {RAG}-Enhanced {LLM} for Intelligent Fault Diagnosis via Reinforcement Learning},
  journal = {Adv. Eng. Inform.},
  volume  = {69},
  pages   = {103864},
  year    = {2026}
}

@inproceedings{Wang2025CausalRAG,
  author    = {Wang, Nengbo and Han, Xiaotian and Singh, Jagdip and Ma, Jing and Chaudhary, Vipin},
  title     = {{CausalRAG}: Integrating Causal Graphs into Retrieval-Augmented Generation},
  booktitle = {Findings Assoc. Comput. Linguistics},
  pages     = {22680--22693},
  year      = {2025}
}

@inproceedings{Lukens2025EvaluationFramework,
  author    = {Lukens, Sarah and Bishof, Matthew and Siddiqui, Nadir and West, Destiny},
  title     = {An Evaluation Framework for Fault Diagnosis Using Technical Manuals in Retrieval-Augmented Large Language Models},
  booktitle = {Annu. Conf. PHM Soc.},
  volume    = {17},
  number    = {1},
  year      = {2025}
}

@article{Janzen2026AvionicFuelPump,
  author    = {Janzen, Felix Leonhard and Moddemann, Lukas and Diedrich, Alexander and Niggemann, Oliver},
  title     = {Avionic Main Fuel Pump Simulation and Fault-Diagnosis Benchmark},
  publisher = {arXiv},
  journal = {arXiv preprint arXiv:2604.22869},
  year      = {2026},
  doi       = {10.48550/ARXIV.2604.22869}
}

@article{deBoer2025,
  author  = {de Boer, Maaike and Smit, Quirine and van Bekkum, Michael and Meyer-Vitali, Andr{\'e} and Schmid, Thomas},
  title   = {Design Patterns for Large Language Model Based Neuro-Symbolic Systems},
  journal = {Neurosymbolic Artif. Intell.},
  volume  = {1},
  year    = {2025},
  pages={1-20}
}

@inproceedings{Arazzi2025,
  author    = {Arazzi, Marco and Ligari, Davide and Nicolazzo, Serena and Nocera, Antonino},
  title     = {Augmented Knowledge Graph Querying Leveraging {LLMs}},
  booktitle = {2025 Int. Joint Conf. Neural Netw.},
  pages     = {1--8},
  year      = {2025}
}

@article{Chen2025,
  author  = {Chen, Xuefeng and Lei, Yaguo and Li, Yanfu and Parkinson, Simon and Li, Xiang and Liu, Jinxin and Lu, Fan and Wang, Huan and Wang, Zisheng and Yang, Bin and Ye, Shilong and Zhao, Zhibin},
  title   = {Large Models for Machine Monitoring and Fault Diagnostics},
  journal = {J. Dyn. Monit. Diagn.},
  year    = {2025},
  volume={4},
    number={2},
pages={76--90}
}

@article{Ma2025,
  author  = {Ma, Yunfei and Zheng, Shuai and Yang, Zheng and Pan, Hongcheng and Hong, Jun},
  title   = {A Knowledge-Graph Enhanced Large Language Model-Based Fault Diagnostic Reasoning and Maintenance Decision Support Pipeline towards Industry 5.0},
  journal = {Int. J. Prod. Res.},
  pages   = {1--22},
  year    = {2025}
}

@inproceedings{merkelbach2024u,
  author    = {Merkelbach, Silke and Diedrich, Alexander and Sztyber-Betley, Anna and Trav{\'e}-Massuy{\`e}s, Louise and Chanthery, Elodie and Niggemann, Oliver and Dumitrescu, Roman},
  title     = {Using Multi-Modal {LLMs} to Create Models for Fault Diagnosis},
  booktitle = {Int. Conf. Princ. Diagnosis Resilient Syst.},
  volume    = {125},
    pages =	{31:1--31:15},
  series =	{Open Access Series in Informatics (OASIcs)},
  ISBN =	{978-3-95977-356-0},
  ISSN =	{2190-6807},
  year      = {2024}
}

@article{Janowicz2019,
  author  = {Janowicz, Krzysztof and Haller, Armin and Cox, Simon J. D. and Le Phuoc, Danh and Lefran{\c{c}}ois, Maxime},
  title   = {{SOSA}: A Lightweight Ontology for Sensors, Observations, Samples, and Actuators},
  journal = {J. Web Semantics},
  volume  = {56},
  pages   = {1--10},
  year    = {2019}
}

@article{merkelbach2024vqa,
  author  = {Merkelbach, Silke and Diedrich, Alexander and Von Enzberg, Sebastian and Niggemann, Oliver and Dumitrescu, Roman},
  title   = {Towards the Generation of Models for Fault Diagnosis of {CPS} Using {VQA} Models},
  journal = {ML4CPS Conf.},
  year    = {2024}
}

@article{dave2024integrating,
  author  = {Dave, Akshay J. and Nguyen, Tat Nghia and Vilim, Richard B.},
  title   = {Integrating {LLMs} for Explainable Fault Diagnosis in Complex Systems},
  journal = {arXiv preprint arXiv:2402.06695},
  year    = {2024}
}

@article{kang2024quantitative,
  author  = {Kang, Sungmin and An, Gabin and Yoo, Shin},
  title   = {A Quantitative and Qualitative Evaluation of {LLM}-Based Explainable Fault Localization},
  journal = {Proc. ACM Softw. Eng.},
  volume  = {1},
  number  = {FSE},
  pages   = {1424--1446},
  year    = {2024}
}

@inproceedings{yang2024large,
  author    = {Yang, Aidan Z. H. and Le Goues, Claire and Martins, Ruben and Hellendoorn, Vincent},
  title     = {Large Language Models for Test-Free Fault Localization},
  booktitle = {Proc. IEEE/ACM Int. Conf. Softw. Eng.},
  pages     = {165--176},
  year      = {2024}
}

@article{lin2025fd,
  author  = {Lin, Lin and Zhang, Sihao and Fu, Song and Liu, Yikun},
  title   = {{FD-LLM}: Large Language Model for Fault Diagnosis of Complex Equipment},
  journal = {Adv. Eng. Inform.},
  volume  = {65},
  pages   = {103208},
  year    = {2025}
}

@inproceedings{muhlburger2024faultlines,
  author    = {M{\"u}hlburger, Herbert and Wotawa, Franz},
  title     = {{FaultLines}: Evaluating the Efficacy of Open-Source Large Language Models for Fault Detection in Cyber-Physical Systems},
  booktitle = {2024 IEEE Int. Conf. Artif. Intell. Testing},
  pages     = {47--54},
  year      = {2024}
}

@article{tao2025llm,
  author  = {Tao, Laifa and Liu, Haifei and Ning, Guoao and Cao, Wenyan and Huang, Bohao and Lu, Chen},
  title   = {{LLM}-Based Framework for Bearing Fault Diagnosis},
  journal = {Mech. Syst. Signal Process.},
  volume  = {224},
  pages   = {112127},
  year    = {2025}
}

@inproceedings{russell2024aad,
  author    = {Russell-Gilbert, Alicia and Sommers, Alexander and Thompson, Andrew and Cummins, Logan and Mittal, Sudip and Rahimi, Shahram and Seale, Maria and Jaboure, Joseph and Arnold, Thomas and Church, Joshua},
  title     = {{AAD-LLM}: Adaptive Anomaly Detection Using Large Language Models},
  booktitle = {2024 IEEE Int. Conf. Big Data},
  pages     = {4194--4203},
  year      = {2024}
}

@inproceedings{heesch2025evaluating,
  author    = {Heesch, Ren{\'e} and Eilermann, Sebastian and Windmann, Alexander and Diedrich, Alexander and Niggemann, Oliver},
  title     = {Evaluating Large Language Models for Real-World Engineering Tasks},
  booktitle = {Australas. Joint Conf. Artif. Intell.},
  pages     = {54--66},
  year      = {2025}
}

@inproceedings{bozzano2025towards,
  author    = {Bozzano, Marco and Cimatti, Alessandro and Griggio, Alberto and Haifani, Fajar},
  title     = {Towards a Unifying View of Fault Propagation Analyses and Notations},
  booktitle = {Int. Symp. Model-Based Saf. Assessment},
  pages     = {367--382},
  year      = {2025}
}

@article{leite2022automated,
  author  = {Leite, Denis and Martins Jr, Aldonso and Rativa, Diego and De Oliveira, Joao F. L. and Maciel, Alexandre M. A.},
  title   = {An Automated Machine Learning Approach for Real-Time Fault Detection and Diagnosis},
  journal = {Sensors},
  volume  = {22},
  number  = {16},
  pages   = {6138},
  year    = {2022}
}

@article{diedrich2025modeling,
  author  = {Diedrich, Alexander and Krysander, Mattias and Heesch, Rene and Niggemann, Oliver},
  title   = {Modeling Cyber--Physical Systems for Fault Diagnosis},
  journal = {IEEE Trans. Syst., Man, Cybern., Syst.}, 
  year={2025},
  volume={55},
  number={12},
  pages={9266-9279},
}

@misc{openmath_rdf,
  title = {{RDF} encodings for OpenMath objects and Content Dictionaries},
  url   = {https://openmath.org/om-rdf/}
}

@INPROCEEDINGS{Kunze2024ACDG,
  author={Kunze, Franz C. and Fay, Alexander},
  booktitle={Proc. IEEE Ind. Electron. Soc. Annu. On-Line Conf. (ONCON)}, 
  title={Dynamic Analysis of Evolving Industrial Alarm Floods Using an Adaptive Causal Directed Graph}, 
  year={2023},
  pages={1-6},
}

@INPROCEEDINGS{Ramonat2024ACDG,
  author={Ramonat, Malte and Kunze, Franz C. and Gehlhoff, Felix and Fay, Alexander},
  booktitle={Proc. IEEE Int. Conf. Emerg. Technol. Factory Autom. (ETFA)}, 
  title={Identifying Root-Causes of Deviations between Simulation and Real Plant Data based on an Adaptive Causal Directed Graph}, 
  year={2024},
  pages={1-8},
}

@inproceedings{vieiradasilva2025mcp,
  author    = {Vieira da Silva, Luis Miguel and K{\"o}cher, Aljosha and
               Gehlhoff, Felix},
  title     = {Beyond formal semantics for capabilities and skills:
               {Model Context Protocol} in manufacturing},
  booktitle = {2025 IEEE 30th Int. Conf. Emerg. Technol. Factory Autom. (ETFA)},
  year      = {2025},
  doi       = {10.1109/ETFA65518.2025.11205601}
}

@article{henkel2026fmagents,
  author  = {Henkel, Vincent and Gehlhoff, Felix and Kube, David and others},
  title   = {Foundation-model-based agents in industrial automation:
             Purposes, capabilities, and open challenges},
  journal = {arXiv preprint arXiv:2605.02592},
  year    = {2026}
}

@inproceedings{yao2023react,
  author    = {Yao, Shunyu and Zhao, Jeffrey and Yu, Dian and Du, Nan and
               Shafran, Izhak and Narasimhan, Karthik and Cao, Yuan},
  title     = {{ReAct}: Synergizing reasoning and acting in language models},
  booktitle = {Int. Conf. Learn. Represent. (ICLR)},
  year      = {2023}
}

@inproceedings{meyer2024sparql,
  author    = {Meyer, Lars-Peter and Frey, Johannes and Brei, Felix and
               Arndt, Natanael},
  title     = {Assessing {SPARQL} capabilities of large language models},
  booktitle = {Proc. 3rd Int. Workshop Nat. Lang. Process. Knowl. Graph
               Creation (NLP4KGC)},
  series    = {CEUR Workshop Proceedings},
  volume    = {3874},
  year      = {2024}
}

\end{document}